\documentclass[lettersize,journal]{IEEEtran}
\usepackage{amsmath,amsfonts}
\usepackage{algorithmic}
\usepackage{algorithm}
\usepackage{array}
\usepackage{textcomp}
\usepackage{stfloats}
\usepackage{verbatim}
\usepackage{graphicx}
\usepackage{cite}
\usepackage[table,xcdraw]{xcolor}
\usepackage{colortbl}
\usepackage{hyperref}

\usepackage{subcaption}

\usepackage{xurl}

\begin{document}

\title{Expectations and reality for an E2E service in a 5G bubble network}

\author{HAO QIANG LUO-CHEN, SEBASTIAN B. DAMSGAARD, PER H. CHRISTENSEN, EMIL J. KHATIB (\IEEEmembership{Member,~IEEE}), PREBEN E. MOGENSEN and RAQUEL BARCO
\thanks{Hao Qiang Luo-Chen, Emil J. Khatib and Raquel Barco are with Telecommunication Research Institute, E.T.S. Ingeniería de Telecomunicación, Universidad de Málaga, 29010 Málaga, Spain. Corresponding author: Hao Qiang Luo-Chen (hao@ic.uma.es).

Sebastian B. Damsgaard, Per H. Christensen and Preben E. Mogensen are with Wireless Communication Networks (WCN) Section, Department of Electronic Systems, Aalborg University, 9220 Aalborg, Denmark}
\thanks{Manuscript received XXXX; revised August XXXXX.}}

\markboth{Journal of \LaTeX\ Class Files,~Vol.~14, No.~8, August~2021}%
{Shell \MakeLowercase{\textit{et al.}}: A Sample Article Using IEEEtran.cls for IEEE Journals}


\maketitle

\begin{abstract}

The relevance of communication systems is clearly present in daily life. The paradigm of digital sovereignty addresses the diverse demands for E2E services and conditions from different stakeholders, such as various emergency services. Legacy technologies (such as P25 or TETRA-based systems) remain part of the communication ecosystem, while 5G, along with O-RAN, provides a favourable and versatile infrastructure for fulfilling the previous system role. To deploy fully autonomous bubble networks, practical limitations regarding security and E2E performance are found.  In this work, the implementation implications are demonstrated, and remarks about the future are provided.

\end{abstract}


\section{Context}
\label{sec:contexts}



\IEEEPARstart{A}{s} network technology progresses into a world with heightened geopolitical tensions, the demand for network sovereignty  \cite{bib:network_soverignty} increases both in statal and commercial entities, seeking a strategic independence from external agents. This aspiration for autonomy can be driven by political or technical motives, as well as specific needs for each use case (e.g. availability of components, compatibility with existing infrastructure, etc.). Considering how a public network is enforced for certain configurations and specifications, its rigidity diverts operators’ attention to customised solutions for specific cases. Typically, with infrastructure disconnected from the public domain, Private Networks (PN) \cite{Bib:commercial_tactical_networks} enable the possibility of self-managed networks for verticals from scenarios ranging from rural to industrial.

\begin{figure*}[htb]
    \centering
    \includegraphics[width=2\columnwidth]{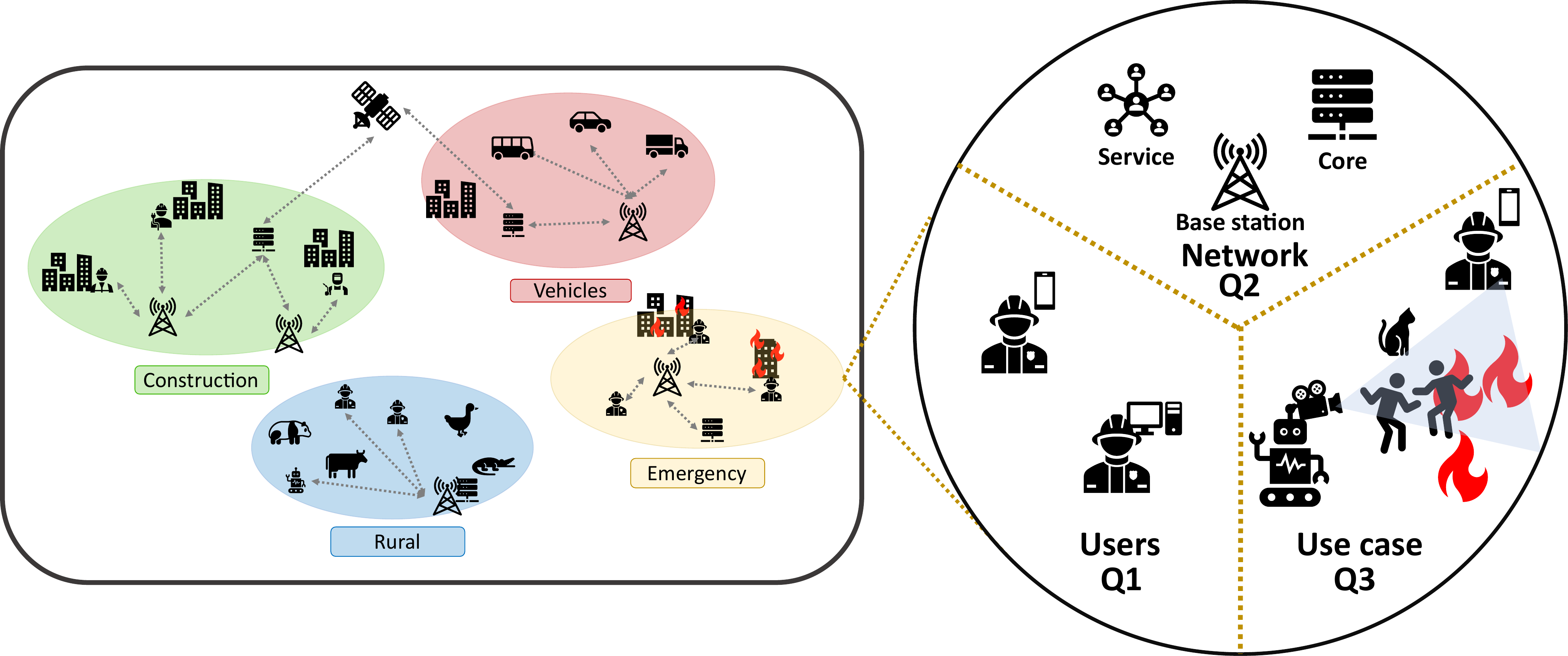}
    \caption{Private networks and use case for bubble networks, with each network element associate to a question of Section \ref{sec:complexity_service}.}
    \label{fig:general_scenario}
\end{figure*}

Bubble Networks (BNs) are a subset of PNs \cite{Bib:commercial_tactical_networks} which are portable infrastructures dedicated to quick deployment for Public Protection and Disaster Relief (PPDR) missions, and their instances aim to cover emergency bodies, such as firefighters or rescue agents, as illustrated in Figure \ref{fig:general_scenario}. Due to their purpose, BNs must empower a broad spectrum of communications agents and services. Surveillance drones, emergency robots, and communications between human users are some examples, and they demand a versatile and flexible end-to-end (E2E) service for applications such as file transfer, real-time audio, and videoconference systems for video streaming, among others.

However, despite the evolution of cellular networks, legacy communication systems are still present and constitute a major factor in communications and the potential deployment of bubble networks. For example, the Danish firefighters rely on a dated TETRA service that only provides audio communication with a limited bandwidth \cite{Bib:navigating_mission_critical}. Given current technological capabilities, legacy solutions underperform at their purpose due to their unsuitability for other multimedia communication. Furthermore, for each service, performance is measured according to different metrics, which must be evaluated and ensured for a satisfactory service, but legacy networks present limited monitoring.

The information sensitivity and connection priority establish security requirements to ensure privacy and integrity within the complex environment and challenging interactions of cellular network elements. Hence, security must be enforced from the lower physical layer to the higher application layer. The connection establishment procedure, the user terminal, the air interface, the connection to the base station, and the usage of the service constitute a wide attack surface for external agents. In previous iterations of cellular networks, such as LTE, an attacker could take advantage of breaches to access the user identity in the air interface \cite{Bib:commercial_tactical_networks}.

Since its design, 5G reconceptualises the composition of a cellular network, centring it around the idea of Service-Based Architecture (SBA), which is based on generic hardware to flexibly deploy network functions according to which and how many network functions are requested. This facilitates incorporating Quality of Service (QoS) metrics and conditions to deliver a satisfactory End-to-End (E2E) service. This addresses the diversity of new use cases, provided services and security breaches, among other challenges. Furthermore, 5G involves security mechanisms for communication for all stages; from the previously unencrypted user identification in older generations, which is now secured with the Subscription Concealed Identifier (SUCI), to the reliance on communication tunnels established with protocols such as Hypertext Transfer Protocol Secure (HTTPS).

Currently, academia and industry are starting the research on 6G of mobile communications. On the contrary, private 5G bubble networks are belated; their deployment faces limitations on commercial user devices and practical implementation challenges for E2E services, aside from particular service and security requirements. Adding to this, the potential users of the network services play a part in scaling the service usage complexity; hence, stakeholders must contemplate their role in designing the service.

This paper explores the practical considerations for deploying an autonomous and secure bubble network, which can provide a full E2E service for an integrated network in emergency use cases. The goal is to overcome the limitations of the legacy TETRA network with a modern solution based on a 5G PN, while the current limitations of commercial equipment are outlined. On the other hand, an outlook is provided for the future prospects of bubble networks. In other words, this work describes the current status of private networks and offers a starting point for reflections to bring closer the reality of bubble networks as solutions for verticals.


The structure of this paper is as follows. Firstly, the concept of BNs is elaborated in Section \ref{sec:bubble_networks}, and the specifications and considerations for an E2E service are described in Section \ref{sec:complexity_service}. Afterwards, in Section \ref{sec:securing_communication}, the security limitations regarding the perspective of communication elements are highlighted. Then, in Section \ref{sec:exploring_reality}, the deployment of a real BN is described with insights, and then discussed in Section \ref{sec:discussion}. Finally, Section \ref{sec:conclusions} gathers the summary of the key ideas.

\section{Bubble networks}
\label{sec:bubble_networks}


BNs, also known as tactical bubbles, are conceived as communication systems for critical missions, built on portable IP-network infrastructure with autonomy to supply communication coverage and capacity, and are self-sustaining \cite{Bib:commercial_tactical_networks}. BNs are characterised by their flexibility, scalability and portability with the aim of acting quickly, usually under minimal prior information about operational and situational conditions. The most common configuration is a completely isolated setting, but a backhaul connection can also be implemented in certain cases for external services or even interconnection between BNs.

Generally, the corresponding administrator acts as their own operator through a virtual network operator profile. This aims at enabling custom policies and priorities in the network and to remove any reliance on public infrastructure that can lead to issues such as congestion, disruption by failures caused by disasters or vulnerabilities that lead to attacks. Furthermore, BNs must contemplate specifications of latency, reliability, availability and security \cite{bib:field_trial_bubble}, as the diversity of services encompasses remote control of drones, sensor data transmission, group video, push-to-talk audio and high user traffic, all of which are common in modern disaster response operations.

Given the critical and sensitive nature of information across the infrastructure in BNs, ensuring security is fundamental for the respective authorities. While public networks are enforced for configurations whose specifications are not always adequate, BNs can be customised in this field. Although strict control can be applied to user identities and access, private information, such as user data and organisation details, has to be protected to avoid leakage or unwanted manipulation.

\section{Provisioning the service}
\label{sec:complexity_service}

To accommodate the E2E service for a use case in an SBA and fulfil its quality requirements, the network must be designed according to some criteria that address the following questions: Q1) \textit{Who are the potential users?}, Q2) \textit{How should the network be constructed?}, and, Q3) \textit{Can the service be monitored appropriately?}. The successive subsections approach each question.

\subsection{Who are the potential users? - Limitations due to the devices}

\label{sec:type_users}

In emergency situations, communications face highly non-ideal scenarios; in the firefighters' case, the devices transit buildings, from indoor to outdoor and vice versa, with multi-path reflections and shadowing effects. All 5G use cases (mMTC, eMBB and URRLC) can coexist in emergency contexts \cite{bib:field_trial_bubble}. For example, mMTC in distributed IoT sensors, URRLC in remote drone control, and eMBB in group videos for streaming the fire condition. From robots, drones and terminals with advanced modems to simple commercial user devices, the designed communication infrastructure should be centred on heterogeneous ecosystems to prevent technology incompatibility in establishing the link.

Research, experimental and industrial equipment offer cutting-edge technology which can update its specialised hardware and software to adapt them to network necessities.

The narrowest technical case is when the human user is involved in the video case, so it is the priority for network design. Unlike robots or machine-only devices, humans cannot compensate for the signal (audio, video, files) deficiencies with processing algorithms, so the performance metrics should satisfy quality conditions, and this will be described in Section \ref{sec:q3_monitoring}.

However, the main communication agents are human users who are mainly from a non-technical background; consequently, a high presence of commercial mobile phones is expected, as the general population is accustomed to them. Because of the commercial terminals, the communication ecosystem should contemplate compatibility issues. The diversity of technologies (mmWaves, 5G SA, eSIMs, etc.) is not supported by any user device, and the broad existing market hinders the network potential from being exploited appropriately \cite{bib:csg}. Likewise, commercial UEs do not support flexibility for updating their hardware.





\subsection{How should the network be constructed? - Choosing the elements}

The SBA architecture of 5G allows it to adapt to the use case via virtualised network functions running over generic hardware. This is a major advancement with respect to the rigid architecture of prior generations. The emergency scenario is characterised by a fast response; therefore, the infrastructure portability and quick deployment are mandatory to fulfil that requirement. Because of this, the network components should be chosen to be compact and minimal, at least for an a basic configuration, to provide service to the users. In this sense, Figure \ref{fig:general_scenario} shows that the indispensable elements are:

\begin{enumerate}

\item Base station: also known as gNB in 5G. This provides the radio access network (RAN) communication to the user device. The Open-RAN (O-RAN) paradigm proposes interfaces and ideas for enabling a vendor-agnostic solution. The availability of multiple gNBs extends coverage; however, this could potentially hinder the infrastructure's autonomy due to an increase in attachments. 

\item Core: it manages the data flows and steers the traffic to the desired service.  Within 5G, the equipment can be generic, instead of being restricted to proprietary solutions. For example, there are also open-source solutions, such as Open 5GS, for its implementation.

\item Network: the IP-based design of modern cellular networks makes indispensable elements such as routers and/or switches for communicating the elements.

\end{enumerate}

In the current virtualisation trend, the disaggregation of logical network functions and physical equipment eases the network reconfiguration in each case. Moreover, software compatibility issues are solved using container technologies such as Docker. 

At the other end of the scale, bubble networks present limitations in relation to resources. The design of an independent bubble network is intrinsic to deploying a self-hosted service solution, with no reliance on external resources. Under this premise, the hardware and software availability tends to be more limited. However, the volatility of the volume of users inside each bubble leads to a design that contemplates scalability to adapt to it.

Concerning the network architecture, it should be open to interactions with other bubbles, as they could offer complementary functions and information. Generally, services expect a central coordinator for connecting the application domains, contrary to the federation principle, where components are collaborators at the same level, instead of establishing a strict hierarchy. In emergency situations, the affected areas can span multiple locations and various emergency services come into play. Consequently, the selected network service should be suitable for these occurrences following a federated architecture, as well as the infrastructure, in order to support capabilities for removing components with minimal impact on the rest of the elements.


\subsection{Can the service be monitored appropriately? - Performance assurance}
\label{sec:q3_monitoring}

QoS is defined according to the scenario context, and how it is quantified depends on distinct indicators for each service \cite{Bib:ml_kqi_xr}. For instance, when the scenario implies a URLLC service, latency and reliability are the main Key Performance Indicators (KPIs). Then, at the service level, applications such as audio, file transfer, and video streaming, among others, measure their quality via Key Quality Indicators (KQIs), such as framerate or buffering time for video streaming under emergency situations. In consequence, reliable and fine-resolution monitoring tools are required for performance control.

Proprietary service and infrastructure implementations tend to be closer to a black box, displaying challenges for debugging and extracting metrics; in contrast to open-source approaches, which tend to offer accessibility to all data and logs. From low-level indicators to E2E metrics, access to data enables convenient troubleshooting and optimisation of the service delivery. 

Open-source solutions as well as private implementations can suffer from a lack of transparency of functions. Although the code can be inspected, the diagnosis of network function failures or errors should be transparent. The chosen service implementation, or equivalently the infrastructure, must enable points in the chain of elements and functions for retrieving performance metrics, which usually necessitate specific tools. 

From a development perspective, the current inclination is to migrate to web-based interfaces for delivering services. Most web browsers incorporate developer tools for performance monitoring and extracting metrics. For instance, as multimedia content is streamed through WebRTC for real-time communication, to monitor its performance stats, the navigator is embedded with developer tools (\textit{about:webrtc} in Firefox, \textit{edge://webrtc-internals} in Edge or \textit{chrome://webrtc-internals} in Chrome). This tool is an API which enables data gathering from an identified device, stream and source.

\section{Securing the communication}
\label{sec:securing_communication}

BN's isolation from external networks avoids breaches and service interruptions originating from them, and enables custom security configurations, which must be ensured from an E2E perspective. In this section, the security is analysed through several communication perspectives as follows. First, the service application must comply with an E2E security. Then, the SIM card defines encryption profiles for connecting to the network. Lastly, the signalling protocol requires a similar consideration.

\subsection{Executing the service}

The user information flow must be encrypted in an E2E manner to protect the information. Hence, the starting point is the chosen service/application. Related to Section \ref{sec:type_users}, civil users’ backgrounds should orient the complexity of service security. In the first place, the service should be packaged as a mobile application. Therefore, software engineering practices regarding security should be taken into account.

In the market, existing solutions such as WhatsApp or Telegram are dominating message and multimedia exchange apps, and provide advanced E2E encryption. Furthermore, open-source solutions offer more flexible approaches with a community tackling the attack vectors. For example, a Matrix self-hosted server with Element apps is an open-source solution with high adaptability. Moreover, it adds password control for accessing and reading previous messages, apart from the OAuth 2.0 protocol implementation for authorization management.

Then, the intersection of service features and built-in security practices meets scarce potential candidates, from which the options are further reduced, as it must be user-friendly.

\subsection{Reaching the network}

The next analysed point is the communication initialisation in the UE. In previous generations, the subscriber identity, known as International Mobile Subscriber Identity (IMSI), was openly obtainable after its transmission to the air interface. In 5G, the novel 5G Authentication and Key Agreement (5G-AKA) procedure applies randomised public key encryption to protect the Subscription Permanent Identifier (SUPI), and convert it to the Subscription Concealed Identifier (SUCI) \cite{Bib:enhanced_symmetric_5g_aka}. This identification is encrypted according to schemes: profile A and profile B (compressed and uncompressed).


The network key encryption must have a matching configuration with respect to the user profile to start the corresponding authentication procedure. Then, diverse hierarchically-organised keys are derived and distributed (see Section 6.2 in \cite{Bib:etsi_ts_133_501}). Likewise, the interaction of network elements via interfaces must ensure data confidentiality and integrity.


In consequence, all terminals must be compatible with the chosen identity encryption. In view of the heterogeneity of UEs, testing their capabilities for supporting encryption profiles is a mandatory step before a BN is deployed.

\subsection{Tunneling the connection}

In the SBA premise, 5G signalling is based on HTTP, alongside other protocols such as 5GMM and 5GSM, within its core management to connect functions. This adoption of HTTP establishes server-based interfaces where a network function (producer) offers a service to another one (consumer). Moreover, 5G also follows the architectural principles of REST, which splits the elements’ roles into clients and server, who request and respond, respectively.

Similarly to the core, any application requested by users (clients) should be a secure service (server). Hence, in this stage, classical cybersecurity aspects come into play. The service should be compatible with and demand protocols such as HTTPS, which relies on TLS for encrypting data during the client-server exchange. Consequently, valid certificates are mandatory for a secure service, and these digital signatures serve to bind the server identity to a public key. Then, web-based interface applications require certificates issued by a trusted entity known as a Certificate Authority (CA) and the acquisition of a domain for the service application installed in the bubble network. This, in turn, would need a local DNS to resolve domain names.

Let’s Encrypt \cite{bib:lets_encrypt} is the CA embraced by a substantial amount of entities for free certificates with automatic request and revocation through the ACME protocol, and is usually helped by Certbot, an ACME client for a full HTTPS deployment. The lifetime of these certificates is established at 90 days.

This aspect must be handled in the posterior pre-deployment network stage, as connection to external networks is not guaranteed. In addition, the 90-day cycle, or any other period, of the certificates forces a periodic renewal process for extending their validity, aside from the domain purchase.

\section{Showcase of emergency-oriented communication}
\label{sec:exploring_reality}

In this section, a real BN deployment is described, discussing practical issues and E2E performance to illustrate limitations in a real context, addressing the questions in Section \ref{sec:complexity_service} and the security requirements established in Section \ref{sec:securing_communication}. In the first place, the use case is defined, and the hardware and software components are chosen. Afterwards, the security steps to implemente HTTPS and evaluating the SIM-profiles are described, confirming limitations of commercial devices. Finally, the performance is measured to demonstrate the network's suitability.

\subsection{Use case}

The bubble network is designed for emergency communications in a building to recreate a scenario which firefighters face. This involves indoor and outdoor, and transitions, communication between the user and the gNB. 

Classically, this use case relied on audio transmission, under bandwidth restrictions, with a TETRA-based system. Therefore, the inclusion of video-streaming capabilities in the communication, while secured in an E2E perspective, is a reasonable step, as it provides relevant information for firefighters.

\begin{figure}[htb]
\centering
\includegraphics[width=0.75\linewidth]{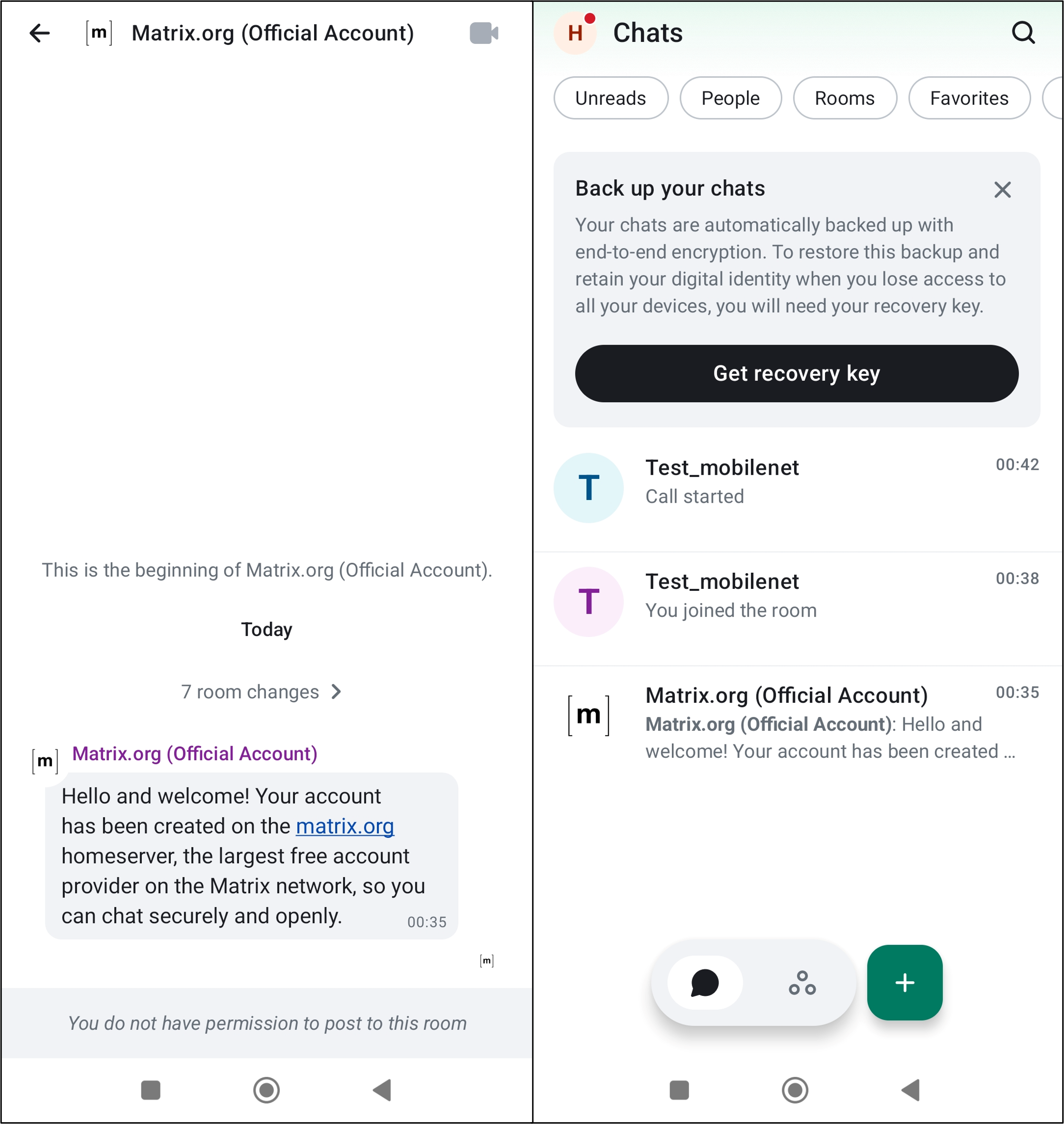}
\caption{Application simplicity.}
\label{fig:matrix_example}
\end{figure}

Regarding Q1, the staff are not required to have technical training, only familiarisation with the previous push-to-talk audio system. Hence, the UE devices must be common civil terminals with 5G connection, and the service must be chosen to be user-friendly and as an app, as shown in Figure \ref{fig:matrix_example}.

\subsection{Network elements}

\begin{figure}[htb]
\centering
\includegraphics[width=0.7\linewidth]{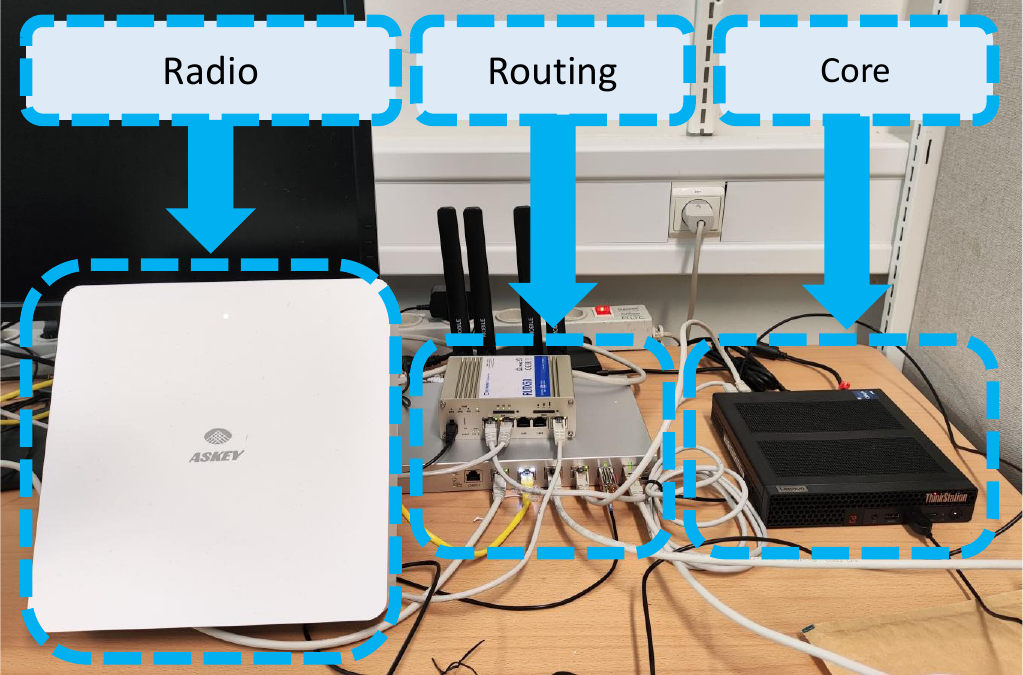}
\caption{Testbed components.}
\label{fig:testbed}
\end{figure}

To address Q2 from a hardware perspective, minimal equipment to launch the service is desirable, for its transport and quick deployment. In this case, the main infrastructure consists of an O-RAN compliant RAN (Node-H Askey 5G Enterprise Small Cell – SCE2120) with private Node-H software and a workstation with a virtualised 5G core (ThinkStation P3 Tiny Workstation), 2 types of virtualised 5G cores are evaluated: Open 5Gs and a proprietary core solution from Cumucore. As the core equipment is generic, a Kubuntu 24.04 LTS is chosen for compatibility with Linux-based programmes. Furthermore, for data routing, a switch (XG 6 PoE (Gen1)) and a router (Teltonika RUTX50) complete the network testbed, as shown in Figure \ref{fig:testbed}. For representative diversity, the following user devices were chosen: UE1) iPhone 17, UE2) Xiaomi Poco F5, UE3) Teltonika RUTX50 (apart from the router), and UE4) Nothing Phone 2a. All of them are compatible with 5G-SA in terms of hardware. The used SIM cards are from Sysmocom for custom configurability, and they are set up with all encryption profiles (A, B compressed and B uncompressed). PySIM and a SIM reader/writer were used to apply the configurations.

\subsection{Deploying the service}

From the service perspective, the chosen video-streaming is based on Element clients, and the corresponding self-hosted server is over a Synapse implementation of a Matrix server. This is because Matrix supports relevant functions for emergencies: audio calls, video streaming, file transfer, etc. In addition, its federated architecture enables scalable networks with users grouped in rooms, while all information is encrypted E2E. The server is implemented with Docker in the core to avoid compatibility issues. Moreover, prior to deployment, a valid domain and a certificate were requested to fulfil the HTTPS requirements, and a local DNS was configured to resolve the domain name.

A practical security challenge is found in SIM-encryption compatibility, with partial capabilities in the profiles, which is summarised in Table \ref{tab:compatibility}. In spite of UEs’ hardware compatibility with 5G-SA, each core implementation responded differently to the encryption profiles. Due to the security requirements of UE1 (iPhone), profile B uncompressed was not accepted. Moreover, the terminals should be configured as 5G SA as the only connection method; otherwise, they will not attach properly, even if they have 5G SA as a possible alternative. Apart from these findings, currently, not so many devices support the SA version of 5G. Remarkably, with UE4, the attachment in the network was successful, but it was always disconnected after one minute. The main hypothesis is that the terminal was expecting a specific core configuration, but said configuration was not fulfilled, so a timer ran out, and the connection was finished. All these obstacles indicate that operation with a large diversity of user devices within a bubble network is far from trivial.



\begin{table}[htb]
\caption{SUCI profile and terminal compatibility analysis, with green as working, red as not operative and orange as partial operation. O-5GS = Open-5GS and C = Cumucore, and Un = Uncompressed and Co = Compressed. }
\label{tab:compatibility}
\begin{tabular}{|cc|cc|cc|cc|ll|}
\hline
\multicolumn{2}{|c|}{SUCI}    & \multicolumn{2}{c|}{UE1}                                                 & \multicolumn{2}{c|}{UE2}                                                 & \multicolumn{2}{c|}{UE3}                                                 & \multicolumn{2}{l|}{UE4}                                                 \\ \hline
\multicolumn{2}{|c|}{Profile} & \multicolumn{1}{c|}{O-5GS}                    & C                        & \multicolumn{1}{c|}{O-5GS}                    & C                        & \multicolumn{1}{c|}{O-5GS}                    & C                        & \multicolumn{1}{c|}{O-5GS}                    & \multicolumn{1}{c|}{C}   \\ \hline
\multicolumn{1}{|c|}{A} & -   & \multicolumn{1}{c|}{\cellcolor[HTML]{67FD9A}} & \cellcolor[HTML]{FD6864} & \multicolumn{1}{c|}{\cellcolor[HTML]{67FD9A}} & \cellcolor[HTML]{FD6864} & \multicolumn{1}{c|}{\cellcolor[HTML]{67FD9A}} & \cellcolor[HTML]{FD6864} & \multicolumn{1}{l|}{\cellcolor[HTML]{FFCC67}} & \cellcolor[HTML]{FD6864} \\ \hline
\multicolumn{1}{|c|}{B} & Un & \multicolumn{1}{c|}{\cellcolor[HTML]{FD6864}} & \cellcolor[HTML]{FD6864} & \multicolumn{1}{c|}{\cellcolor[HTML]{FD6864}} & \cellcolor[HTML]{67FD9A} & \multicolumn{1}{c|}{\cellcolor[HTML]{FD6864}} & \cellcolor[HTML]{67FD9A} & \multicolumn{1}{l|}{\cellcolor[HTML]{FD6864}} & \cellcolor[HTML]{FFCC67} \\ \hline
\multicolumn{1}{|c|}{B} & Co & \multicolumn{1}{c|}{\cellcolor[HTML]{FD6864}} & \cellcolor[HTML]{67FD9A} & \multicolumn{1}{c|}{\cellcolor[HTML]{FD6864}} & \cellcolor[HTML]{67FD9A} & \multicolumn{1}{c|}{\cellcolor[HTML]{FD6864}} & \cellcolor[HTML]{67FD9A} & \multicolumn{1}{l|}{\cellcolor[HTML]{FD6864}} & \cellcolor[HTML]{FFCC67} \\ \hline
\end{tabular}
\end{table}

\subsection{Performance evaluation}

\begin{figure*}[htb]
\centering
\begin{subfigure}{0.75\columnwidth}
\includegraphics[width=1\linewidth]{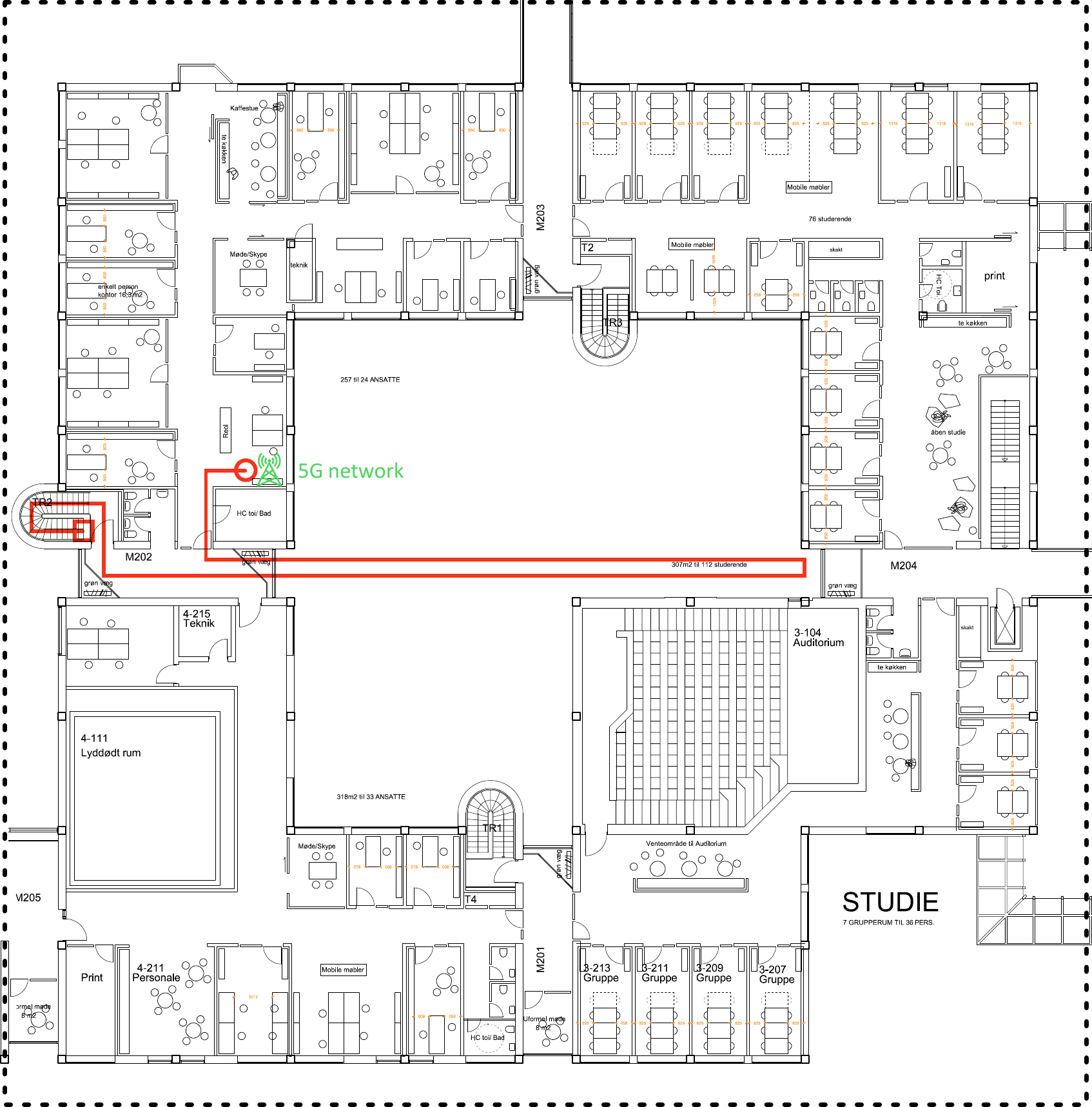}
    \caption{Floor 0}
    \label{fig:map_1}
\end{subfigure}
\begin{subfigure}{0.77\columnwidth}
\includegraphics[width=1\linewidth]{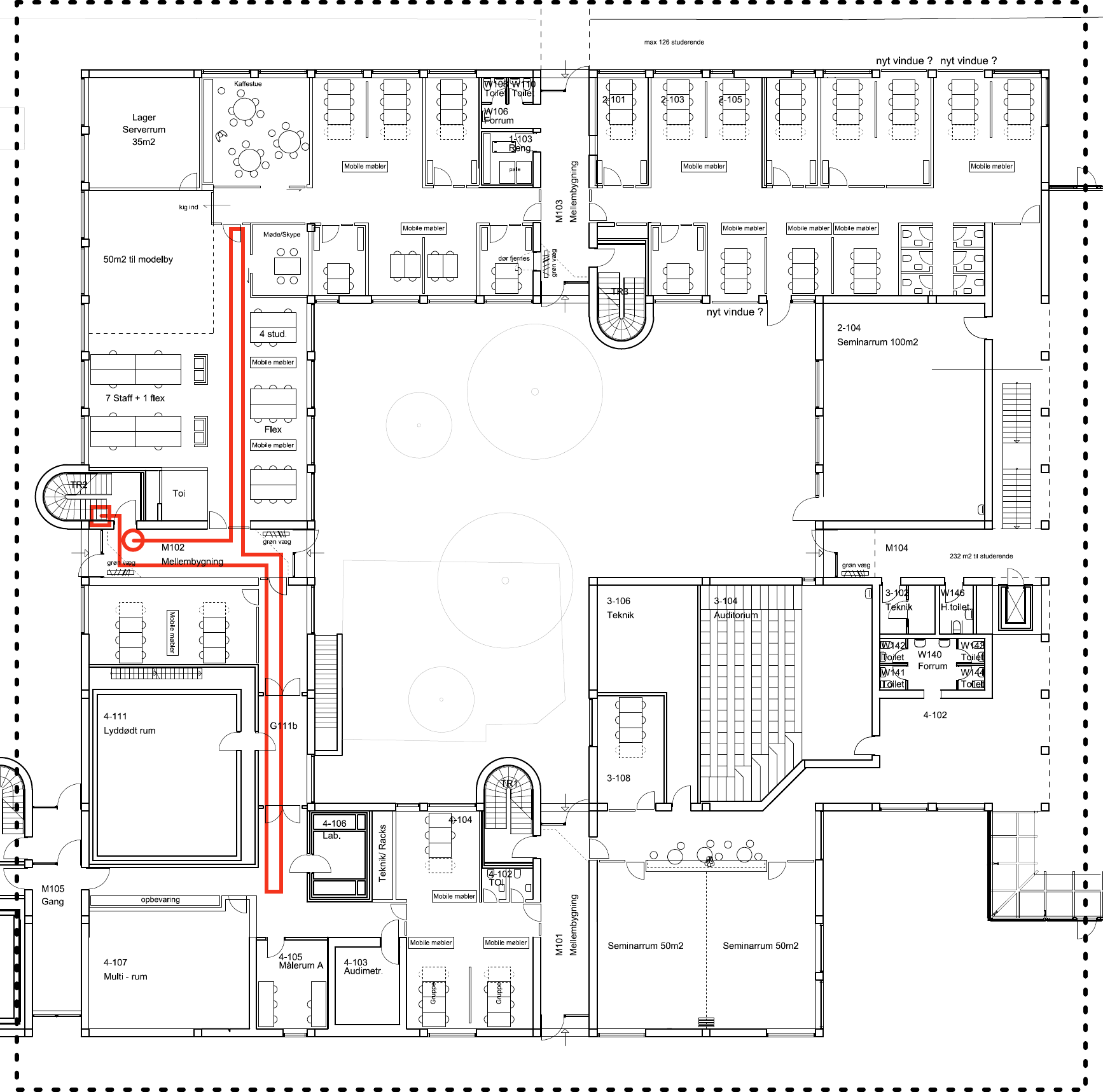}
    \caption{Floor 1}
    \label{fig:map_2}
\end{subfigure}

\caption{Building of the use case. The measurement path is highlighted in red and the 5G network in green.}
\label{fig:real_scenario}
\end{figure*}

To consider the aspects of Q3, in order to evaluate the E2E performance, a measurement campaign has been carried out in the facilities of Wireless Communication Networks in Aalborg University. This building consists of a typical firefighter action scenario, cluttered rooms where the signals suffer from multipath propagation. The server is fixed within this room with a user connected to the video-streaming service. Then, one UE with mobility traverses diverse communication situations, represented in Figures \ref{fig:map_1} and \ref{fig:map_2}: in the same room, different rooms but on the same floor, and different rooms on an upper floor.

From this, metrics from low-level connection characteristics as well as service-related metrics can be obtained.

In Table \ref{tab:stats_results}, the key metrics for this service have been analysed. In general, the communication system exhibits stable behaviours regarding Round Trip Time (RTT), audio sample rate and frame rate. The median ($50 \%$) is adequate in all metrics, as the analysed KQIs exhibit that the video transmission is fluid. The E2E service is sufficient for communication; as expected, some service degradation happens when the communication is hindered by obstacles and non-line-of-sight conditions. The underperformance moments happen when the service is transmitted from another upper floor, where communication quality decreases with a significant increase of RTT and a drop to 0 of the other metrics.

\begin{table}[htb]
\centering
\caption{Statistics of measurements.}
\label{tab:stats_results}
\begin{tabular}{cccc}
\hline
 & \textbf{RTT [ms]} & \textbf{Audio [samples/s]} & \textbf{Video [frames/s]} \\ \hline
Min                & 10                & 0                          & 0                              \\
25\%               & 17                & 47799.62                   & 28                             \\
50\%               & 20                & 47981.37                   & 29                             \\
75\%               & 24                & 48150.08                   & 30                             \\
Max                & 4509              & 49221.62                   & 33                             \\ \hline
\end{tabular}
\end{table}

\section{Discussion and future paths}
\label{sec:discussion}

\subsection{Real implementation}

In Section \ref{sec:exploring_reality}, a real operative network has been deployed, and practical issues are identified that can shape the design of BNs, limiting the complexity of certain network segments. The expected goal for BNs is not achieved, as they are far from easy integration, implementation and evaluation of commercial solutions.

For example, from a hardware perspective, despite 5G SA support in the RAN and core, SIM profiles’ compatibility is not extensively implemented in commercial user devices.  Conversely, few applications/services are adequate for a federated architecture in real-time multimedia transmission, apart from managing user groups or rooms, file transfer, and other complementary functions. Matrix fulfils the service requirements, but it demands a manual workflow to secure the connection. In this regard, open-source solutions are recommended, although previous verification stages are required for identifying security breaches.

Regarding sustaining self-sufficiency, power autonomy is not always guaranteed. In the case of Section \ref{sec:exploring_reality}, a battery could supply the system for several hours. Nonetheless, the system design would require energy-optimisation mechanisms for more demanding deployments.

Moreover, legal restrictions must be reconsidered to take into account the coexistence of urgent applications of bubble networks and civilian networks; for instance, the spectrum usage can be restricted, but the overlapping and allowance may be necessary. Likewise, future research should aim to facilitate practical implementations from commercial devices, which are still far from being accessible.

\subsection{Facing uncertainty}


A key challenge not addressed in BNs’ deployment is the lack of prior planning. Commercial networks count on comprehensive pre-deployment studies of terrain and communication conditions to anticipate challenges arising from the scenario, but this is not possible for BNs. For instance, the common non-line of sight benefits of smart surfaces for redirecting transmissions but their placement is previously examined. Accordingly, there must be an operational protocol and support tools for examining the environmental conditions in case of an emergency. For this purpose, the Integrated Sensing, Communication, and Computation (ISCC) paradigm \cite{bib:survey_sensing} exploits the transmitted signals to communicate and to collect information about the presence of objects or tracking elements. Furthermore, low-level radio signals can be merged with mobile sensors for crowdsensing data (multi-modal, such as video, audio, etc.)  to extract more complete scenario information for characterisation and to anticipate network conditioning.

On the other hand, the emergence of other infrastructure, such as Non-Terrestrial Network (NTN) communications, should complement classical cellular networks; both technologies must coexist to extend coverage and capacity for E2E services. NTN communication will offer a flexible approach for connecting to other bubbles.

In addition, complete awareness of network events and data is emphasised for feeding Artificial Intelligence (AI) algorithms, which solve security \cite{Bib:ai_cyber_security} to E2E QoS optimisation \cite{Bib:ml_kqi_xr} tasks. To leverage the potential of advanced algorithms, the data management must integrate secured monitoring into its pipeline. BNs’ nature leads to potentially more erratic activities than common commercial networks. Consequently, data must be monitored to select suitable and high-quality samples for the AI algorithms. For instance, the network should have access to an estimation of the user's positioning for improved management. User localisation information depends on time- or power-based metrics, both of which depend on the quality and stability of the received signal. Another example is the detection and diagnosis of degradations; all these functions rely on non-common network status, whose scarcity of data can be more pronounced in the context of autonomous networks. Finally, data integrity must be secured due to the rise of attack methods \cite{Bib:taxonomy_attacks}.

The Zero Touch Network (ZTN) defines a network automation vision \cite{Bib:zero_touch_6g} which can tackle deployment challenges, as it spans from initial planning to its performance optimisation and maintenance; and, for this purpose, the rise of agentic AI can contribute to the ZTN objective with intelligent and autonomous interactions with the network. Nevertheless, it requires access to documentation, code and context, which can be scarce and insufficient for proprietary solutions. Likewise, ZTN implementations are not near materialising, due to difficulties arising from commercial solutions.



\section{Summary}
\label{sec:conclusions}

5G PNs' independence from public infrastructure leads to customisation of BNs for diverse use cases, such as for emergency communications. In this work, the 5G potential to improve an E2E service in emergency communication is explored using commercial user terminals, depicting the practical implementation and security challenges.

\color{black}

\section*{Acknowledgments}
This work was supported in part by Spanish Ministry of Economic Affairs and Digital Transformation and European Union-NextGenerationEU within the framework ‘‘Recuperación, Transformación y Resiliencia y el Mecanismo de Recuperación y Resiliencia’’ under the project Massive AI for the Open RadIo 5G/6G network (MAORI).



%
\bibliographystyle{ieeetr}

\section*{Biography}

\vskip -2\baselineskip plus -1fil

\begin{IEEEbiographynophoto}{HAO QIANG LUO-CHEN (hao@ic.uma.es) } is a Ph.D. candidate in Telecommunications from the University of Málaga, Spain. His research interests are self-healing, user localisation, AI security and energy efficiency.
\end{IEEEbiographynophoto}

\vskip -2\baselineskip plus -1fil

\begin{IEEEbiographynophoto}{SEBASTIAN BRO DAMSGAARD (emil@uma.es) } (Member, IEEE) received the Ph.D. degree focusing on “5G-Enabled Autonomous Mobile Robotic Systems.” from Aalborg University in 2026. 
\end{IEEEbiographynophoto}

\vskip -2\baselineskip plus -1fil

\begin{IEEEbiographynophoto}{PER H. CHRISTENSEN (phc@es.aau.dk) } graduated from the Danish Technical University of Engineering in 1980. He has held positions in R\&D and management in the telecommunication industry (Dancall Radio, Sony Mobile, Infineon, and Intel). He is lab engineer in Aalborg University.
\end{IEEEbiographynophoto}

\vskip -2\baselineskip plus -1fil

\begin{IEEEbiographynophoto}{EMIL J. KHATIB (emil@uma.es) } (Member, IEEE) received the Ph.D. degree in 2017 from the University of Málaga. His research interest includes security and localization in B5G/6G networks.
\end{IEEEbiographynophoto}

\vskip -2\baselineskip plus -1fil

\begin{IEEEbiographynophoto}{PREBEN E. MOGENSEN (pm@es.aau.dk) } became a full professor at Aalborg University in 2000, where he is currently leading the Wireless Communication Networks Section. His current research interests include industrial use cases for 5G, 5G evolution, and 6G. He is a Bell Labs Fellow.
\end{IEEEbiographynophoto}

\vskip -2\baselineskip plus -1fil

\begin{IEEEbiographynophoto}{RAQUEL BARCO (rbarco@uma.es) } is Ph.D. in telecommunications from the University of Málaga, where she is currently Full Professor, specialized in mobile communication networks and smart-cities.
\end{IEEEbiographynophoto}

\vfill

\end{document}